\documentclass[letterpaper, 11pt]{article}

\usepackage{amsmath, amssymb, amsfonts, amsthm}
\usepackage{bm}
\usepackage{mathtools}
\usepackage{mathrsfs}
\usepackage{geometry}
\usepackage{setspace}
\usepackage[utf8]{inputenc}
\usepackage[T1]{fontenc}
\usepackage{lmodern}
\usepackage{graphicx}
\usepackage[dvipsnames]{xcolor}
\usepackage{verbatim}
\usepackage{cancel}
\usepackage{comment}
\usepackage{booktabs}
\usepackage{tabularx}
\usepackage{array}
\usepackage{float}
\floatstyle{ruled}
\newfloat{algorithm}{tbp}{loa}
\floatname{algorithm}{Algorithm}
\floatstyle{plain}
\usepackage{colortbl}

\definecolor{pqhead}{RGB}{232,239,246}
\definecolor{pqrule}{RGB}{157,174,190}

\usepackage[numbers]{natbib}

\usepackage{enumitem}

\usepackage{indentfirst}
\theoremstyle{plain}
\newtheorem{thm}{Theorem}[section]
\newtheorem{lemma}[thm]{Lemma}
\newtheorem{prop}[thm]{Proposition}
\newtheorem{cor}[thm]{Corollary}

\newcommand{\ba}{\mathbf{a}}
\newcommand{\bb}{\mathbf{b}}

\newcommand{\Z}{\mathbb{Z}}
\newcommand{\F}{\mathbb{F}}
\newcommand{\bv}{\mathbf{v}}
\newcommand{\bx}{\mathbf{x}}
\newcommand{\by}{\mathbf{y}}
\newcommand{\bc}{\mathbf{c}}
\newcommand{\cC}{\mathcal{C}}
\newcommand{\abs}[1]{\left| #1 \right|}
\newcommand{\floor}[1]{\left\lfloor #1 \right\rfloor}
\newcommand{\ceil}[1]{\left\lceil #1 \right\rceil}
\newcommand{\E}{\mathbb{E}}
\newcommand{\wt}{\mathrm{wt}}

\usepackage{hyperref}
\usepackage[capitalize]{cleveref}

\begin{document}

\title{Constructing Binary Linear Codes Beyond the Gilbert-Varshamov Bound in Subexponential Time}

\author{
Chen Yuan$^{*}$ \qquad Ruiqi Zhu$^{*}$\\[0.8em]
\normalsize $^{*}$Shanghai Jiao Tong University, Shanghai, China\\[0.3em]
\normalsize \texttt{\{chen\_yuan,sjtuzrq7777\}@sjtu.edu.cn}
}
\date{}
\maketitle

\begin{abstract}
We give a deterministic subexponential time algorithm for constructing binary linear codes of length $n$ that exceed the Gilbert-Varshamov bound by a factor of $\Theta(n)$. More precisely, for every fixed $\delta\in(0,1/2)$, there exists a constant $c_\delta>0$ such that, for all sufficiently large $n$, our algorithm outputs a generator matrix of such a code with minimum distance at least $\lfloor\delta n\rfloor+1$ and size at least $c_\delta n\frac{2^n}{\sum_{i=0}^{\lfloor\delta n\rfloor}\binom{n}{i}}.$ The algorithm takes $2^{O_\delta(n/\sqrt{\log n})}$ bit operations and uses polynomial space.
\end{abstract}

\section{Introduction}
The Gilbert-Varshamov (GV) bound \cite{gilbert1952,varshamov1957} guarantees the existence of a binary linear code of length $n$, dimension $k$, and minimum distance at least $D+1$ whenever $1\le k\le n$, $0\le D<n$, and $\sum_{i=0}^{D}\binom{n}{i}\le 2^{n-k}$.

We use logarithms to base two unless otherwise stated. For any fixed $\delta\in(0,1/2)$, the GV bound gives binary linear codes with relative distance at least $\delta$ and rate $1-h(\delta)+o(1)$, where $h(p)=-p\log p-(1-p)\log(1-p)$ for $0<p<1$ is the binary entropy function, with $h(0)=h(1)=0$.

The GV bound has led to two longstanding problems in coding theory. One is to construct codes meeting the bound efficiently and deterministically. The other is to find codes with more codewords than the bound guarantees for the same length and minimum distance.

There are many deterministic constructions of binary codes with positive rate and positive relative distance, beginning with Justesen codes \cite{justesen1972} and including expander codes \cite{sipser-spielman1996}. In the regime where the relative distance approaches $1/2$, Ta-Shma \cite{ta-shma2017} constructed explicit binary linear codes of relative distance at least $(1-\varepsilon)/2$ and rate $\Omega(\varepsilon^{2+o(1)})$ as $\varepsilon\to0$, close to the rate $\Theta(\varepsilon^2)$ given by the GV bound. Jeronimo et al.~\cite{jeronimo-et-al2020} gave efficient decoding algorithms for a variant of these codes. Doron, Mosheiff, and Wootters \cite{dmw2024} studied when concatenating an outer code with a single random binary inner code gives codes approaching the GV bound. Cohen et al.~\cite{cohen-et-al2026} studied another approach based on taking traces of algebraic geometry codes.

Over larger alphabets, Tsfasman, Vl\u{a}du\c{t}, and Zink \cite{tvz1982} showed that algebraic geometry codes can exceed the asymptotic GV bound over square fields of size at least $49$. More recently, Cohen and Manket \cite{cohen-manket2026} proved that the asymptotic GV bound can be exceeded over an alphabet of size $42$. These results do not apply to binary codes.

For binary linear codes of arbitrary fixed rate in $(0,1)$, choosing a random generator matrix takes polynomial time and gives a code approaching the GV bound with high probability. Finding such a matrix deterministically is more difficult. The classical greedy construction takes exponential time at a fixed rate. Porat and Rothschild \cite{porat-rothschild} used the method of conditional expectations to construct a binary linear code meeting the GV bound in $O(n2^k)$ time. Under a computational hardness assumption, Cheraghchi et al.~\cite{csw2006} gave a polynomial time algorithm that outputs a list of matrices, most of which generate codes meeting the GV bound, but does not identify which ones have this property. A deterministic polynomial time construction of binary linear codes meeting the GV bound at all fixed rates remains an open problem; see \cite{grs,dmw2024,cohen-et-al2026}.

Improving the finite length GV bound means finding codes with more codewords than the bound guarantees, without necessarily improving the limiting rate. For general binary codes, Jiang and Vardy \cite{jiang-vardy2004} obtained an improvement by a factor of order $n$ at any fixed relative distance in $(0,0.499]$. Vu and Wu \cite{vu-wu2005} extended this improvement to any fixed alphabet size $q$ and any fixed relative distance in $(0,1-1/q)$.

For linear codes, improvements to the GV bound are harder to obtain. The existence of quasi-cyclic codes meeting or approaching the GV bound was studied by Chen et al.~\cite{chen-peterson-weldon1969}, Kasami \cite{kasami1974}, and Bazzi and Mitter \cite{bazzi-mitter2006}. Using random double circulant codes, Gaborit and Z\'emor \cite{gaborit-zemor2008} improved the GV bound by a factor of order $n$ for binary linear codes of rate one half at certain lengths. For general linear codes over any fixed finite field, Hao et al.~\cite{hao-et-al2022} obtained a factor of order $\sqrt n$ at fixed relative distance. Yuan and Zhu \cite{yuan-zhu2026sqrt} gave another proof of this latter improvement and extended it to quantum codes. Yuan and Zhu \cite{yuan-zhu2026gv} subsequently obtained a factor of order $n$ for linear codes over any fixed finite field of size $q$ at any fixed relative distance in $(0,1-1/q)$, and Saglam \cite{saglam2026} obtained the same factor for binary linear codes over a wider range of distances. Zhu \cite{zhu2026symmetry} studied how to use algebraic structure and limited independence to reduce the amount of randomness needed for such improvements.

These results establish the existence of binary linear codes that improve the finite length GV bound by a factor of order $n$. In this paper, we give a deterministic algorithm that constructs such codes in subexponential time and polynomial space at any fixed relative distance in $(0,1/2)$ and for every sufficiently large length $n$.

\subsection{Our Results}

\begin{thm}\label{thm:main}
Fix a constant $\varepsilon\in(0,1/4)$. There exist a constant $c>0$ and a deterministic algorithm such that, for all sufficiently large $n$ and any integers $D,k$ satisfying $\varepsilon\le D/n\le 1/2-\varepsilon$, $\varepsilon\le k/n\le 1-\varepsilon$ and $\sum_{i=0}^{D}\binom{n}{i}\le cn2^{n-k},$ the algorithm, given $n,D,k$, outputs a generator matrix of a binary linear code of length $n$, dimension $k$, and minimum distance at least $D+1$. The algorithm takes $2^{O_\varepsilon(n/\sqrt{\log n})}$ bit operations and uses polynomial space, where $c$ and the implicit constants depend only on $\varepsilon$.
\end{thm}

At a fixed relative distance, Theorem~\ref{thm:main} gives the following bound on the dimension of the constructed code.

\begin{cor}\label{cor:fixed-delta}
Fix a constant $\delta\in(0,1/2)$. For all sufficiently large $n$, given $n$ and $\lfloor\delta n\rfloor$, a deterministic algorithm constructs a binary linear code of length $n$, minimum distance at least $\lfloor\delta n\rfloor+1$, and dimension $k=n(1-h(\delta))+\frac32\log n+O_\delta(1).$ The algorithm takes $2^{O_\delta(n/\sqrt{\log n})}$ bit operations and uses polynomial space.
\end{cor}

\begin{proof}
Choose $\varepsilon\in(0,1/4)$ sufficiently small that $\varepsilon<\delta<1/2-\varepsilon$ and $\varepsilon<1-h(\delta)<1-\varepsilon$. Let $c$ be a positive rational constant no larger than the constant in Theorem~\ref{thm:main}. Set $D=\lfloor\delta n\rfloor$ and choose the largest integer $k$ in $[0,n]$ satisfying $\sum_{i=0}^{D}\binom{n}{i}\le cn2^{n-k}$. By Stirling's formula, $\sum_{i=0}^{D}\binom{n}{i}=\Theta_\delta(n^{-1/2}2^{nh(\delta)}).$ Hence $k=n(1-h(\delta))+\frac32\log n+O_\delta(1)$. For large $n$, we have $k<n$, so the maximal choice of $k$ also gives $2^k\ge (c/2)n2^n/\sum_{i=0}^{D}\binom{n}{i}$. Since $D/n\to\delta$ and $k/n\to1-h(\delta)$, the hypotheses of Theorem~\ref{thm:main} hold for all sufficiently large $n$. We can compute $k$ in polynomial time using integer arithmetic and then apply the algorithm in Theorem~\ref{thm:main}. Since $\varepsilon$ depends only on $\delta$, the claimed time and space bounds follow.
\end{proof}

For the same length $n$ and distance $\lfloor\delta n\rfloor+1$, the usual GV condition $\sum_{i=0}^{\lfloor\delta n\rfloor}\binom{n}{i}\le 2^{n-k}$ guarantees a dimension of $n(1-h(\delta))+\frac12\log n+O_\delta(1)$. Thus the code in Corollary~\ref{cor:fixed-delta} has $\log n+O_\delta(1)$ additional dimensions, corresponding to a factor of $\Theta(n)$ more codewords. Its limiting rate is still $1-h(\delta)$.

\subsection{Technical Overview}\label{sec:technical-overview}

Fix $\varepsilon,n,D,k$ as in Theorem~\ref{thm:main}. Our goal is to construct a binary linear code of dimension $k$ with no nonzero codeword of weight at most $D$. For a uniformly random binary linear code of dimension $k$, the expected number of such codewords can be of order $n$ when $k$ is close to the largest dimension allowed by Theorem~\ref{thm:main}. Thus the usual argument of showing that this expectation is less than one no longer works.

Following Gaborit and Z\'emor \cite{gaborit-zemor2008}, we count orbits instead of individual codewords. We divide the $n$ coordinates into blocks whose lengths are powers of three, with the largest block length of order $n$. Consider the permutation that cyclically shifts each block by one coordinate. We construct codes invariant under this permutation. The orbit of a vector is the set of distinct vectors obtained by repeatedly applying the permutation, including the original vector. All vectors in an orbit have the same Hamming weight. If one vector in an orbit belongs to the code, then every vector in the orbit belongs to the code. We call an orbit of nonzero codewords of weight at most $D$ a bad orbit. An orbit of size $\Theta(n)$ contains $\Theta(n)$ codewords but needs to be counted only once.

To bound the number of bad orbits of different sizes, we identify each binary block of length $3^i$ with a polynomial modulo $X^{3^i}-1$. By the Chinese remainder theorem, each such block can be represented by $i+1$ field coordinates indexed by $j=0,\ldots,i$. Under one cyclic shift, the $j$-th field coordinate is multiplied by an element of order $3^j$. For a given $j$, the corresponding field is the same for all blocks of length at least $3^j$. We call the collection of all field coordinates with index $j$ across the blocks layer $j$. Since all periods are powers of three, the orbit size of a nonzero vector equals $3^j$, where $j$ is the largest index of a nonzero layer.

We independently construct a random systematic linear code over the corresponding field in each layer. The first coordinates of a codeword in that layer contain the message, and the remaining coordinates are obtained by multiplying the message by a random matrix. Choosing a smaller code dimension in a layer reduces the upper bound on the probability that a fixed nonzero vector in that layer belongs to the random code. Since a vector with a short orbit is zero in all layers with periods larger than its orbit size, we choose smaller code dimensions in the layers with short periods to reduce the expected number of short bad orbits. We increase the code dimension in the layer with the longest period to keep the total binary dimension equal to $k$.

We next consider orbits of the largest size. If all layers of a vector are nonzero, then the probability that it belongs to the random code is at most $2^{-(n-k)}$. Since the largest orbit size is of order $n$, the expected number of bad orbits of this type is at most
\[
\frac{O_\varepsilon(1)}{n}\cdot 2^{-(n-k)}\sum_{i=0}^{D}\binom{n}{i}
\le O_\varepsilon(c),
\]
by the assumption in Theorem~\ref{thm:main}. However, some layers with shorter periods may be zero. Such vectors need to satisfy fewer conditions to belong to the random code. We need to show that requiring these layers to be zero reduces the number of vectors of weight at most $D$ enough to compensate for the increase in the probability bound.

To this end, we divide each block of the largest length into three equal parts. Their coordinatewise sum determines precisely the field coordinates corresponding to the shorter periods. Requiring some of these coordinates to be zero imposes linear constraints on this sum, which we use to obtain an entropy bound. To obtain the additional factor of order $n^{-1/2}$ needed for the finite length improvement, we assign each vector satisfying the given zero conditions and having weight $w$ a probability proportional to $z^w$, choosing $z\in(0,1)$ so that the expected weight equals $D$. By conditioning on the sums of the three parts and on the remaining blocks, we obtain independent triples of bits with fixed parities and show that the probability of any given weight is $O_\varepsilon(n^{-1/2})$. Combining the estimates for all possible sets of nonzero layers and choosing $c$ sufficiently small, we show that the expected number of bad orbits is less than one. The random construction uses only $O_\varepsilon(n)$ random bits.

We then use the method of conditional expectations to fix the random bits one at a time, without enumerating all possible assignments. At each step, the current conditional expectation is the average of the two conditional expectations obtained by setting the next bit to zero and one. We choose the value giving the smaller expectation. Thus the conditional expectation never increases, and only $O_\varepsilon(n)$ steps are needed to fix all random bits.

To compute the conditional expectations, we count, for each possible orbit size, the pairs consisting of an assignment to the unfixed random bits and a message whose codeword is nonzero, has weight at most $D$, and has the specified orbit size. Dividing each count by the corresponding orbit size, summing over all orbit sizes, and dividing by the number of assignments to the unfixed bits gives the desired conditional expectation.

Enumerating all assignments and messages to compute these counts would still take exponential time. Instead, we express each count as the contraction of a Boolean tensor network whose inputs are the unfixed random bits and the message bits. The vertices perform the encoding operations and check that the resulting codeword is nonzero and has the required weight and orbit size. Using Fourier transforms for polynomial multiplication, we construct such a network with $O_\varepsilon(n)$ edges and maximum degree $O_\varepsilon(n^{3/4})$; see Section~\ref{sec:polymult}. The tensor contraction theorem of OpenAI \cite[Theorem D.1]{openaiETH} then allows us to compute each count exactly in $2^{O_\varepsilon(n/\sqrt{\log n})}$ bit operations and polynomial space, without enumerating the inputs.

Since there are $O(\log n)$ possible orbit sizes and $O_\varepsilon(n)$ random bits, the bit fixing stage requires only $O_\varepsilon(n\log n)$ calls to the counting algorithm. We also show in Section~\ref{sec:algorithm} that the parameters of the random code family can be chosen deterministically using only a constant number of additional evaluations of the conditional expectation, where the constant depends only on $\varepsilon$. The total time complexity is therefore $2^{O_\varepsilon(n/\sqrt{\log n})}$, and the same workspace can be reused for all calls. After all random bits have been fixed, the number of bad orbits is a nonnegative integer less than one and hence must be zero. The resulting code has minimum distance at least $D+1$.

\subsection{Organization}

Section~\ref{sec:prelims} recalls the entropy bounds we need, states the Boolean tensor contraction theorem, and gives a tensor network for polynomial multiplication. Section~\ref{sec:linear-factor} constructs the random code family and bounds the expected number of bad orbits. Section~\ref{sec:algorithm} gives the deterministic construction and proves its time and space bounds.

\section{Preliminaries}\label{sec:prelims}
\subsection{Binary linear codes and entropy}

Let $\F_2$ be the binary field. For $\bv\in\F_2^n$, let $\wt(\bv)$ denote its Hamming weight, namely the number of its nonzero coordinates. A binary linear code $\cC$ of length $n$ and dimension $k$ is a $k$-dimensional subspace of $\F_2^n$. Its minimum distance is the smallest weight of a nonzero codeword, its rate is $k/n$, and its relative distance is its minimum distance divided by $n$. The rows of a generator matrix form a basis of the code. For a binary linear space $W$, let $W^\perp$ denote its orthogonal complement under the standard inner product.

For integers $0\le D\le n$, let $V(n,D)=\sum_{i=0}^D\binom{n}{i}$ denote the number of binary vectors of length $n$ and weight at most $D$. By Stirling's formula, for any fixed $\varepsilon\in(0,1/4)$,
\begin{equation}\label{eq:volume}
V(n,D)=\Theta_\varepsilon\left(n^{-1/2}2^{nh(D/n)}\right)
\end{equation}
uniformly for integers $D$ with $\varepsilon\le D/n\le 1/2-\varepsilon$. Indeed, the ratios $\binom{n}{i-1}/\binom{n}{i}=i/(n-i+1)$ for $1\le i\le D$ are at most $(1/2-\varepsilon)/(1/2+\varepsilon)<1$, so $V(n,D)=\Theta_\varepsilon(\binom{n}{D})$. Here and below, a subscript on $O$ or $\Theta$ specifies the parameters on which the implicit constants may depend.

For a random variable $X$ on a finite set with distribution $P$, its entropy in bits is $H(X)=H(P)=-\sum_x P(x)\log P(x)$, where $0\log 0=0$. For distributions $P,Q$ on the same finite set, their relative entropy in bits is $D_2(P\Vert Q)=\sum_{x:P(x)>0}P(x)\log(P(x)/Q(x))$. It is infinite if $Q(x)=0$ for some $x$ with $P(x)>0$. We use the chain rule and subadditivity of entropy, the fact that conditioning cannot increase entropy, and the nonnegativity of relative entropy. We also use Pinsker's inequality in the following form: for every event $A$,
\[
D_2(P\Vert Q)\geq \frac{2}{\ln 2}(P(A)-Q(A))^2.
\]
See \cite{cover-thomas} for these properties. For random variables $X,Y$, write $H(X\mid Y)$ for the conditional entropy of $X$ given $Y$. Let $\operatorname{Bern}(p)$ denote the distribution of a bit that equals $1$ with probability $p$.

An information set of a binary linear space of dimension $a$ is a set of $a$ coordinates such that every vector in the space is uniquely determined by its entries on these coordinates. Such a set exists by Gaussian elimination. Thus if $\mathbf X$ is drawn from this space and each coordinate of $\mathbf X$ equals $1$ with probability at most $p\le 1/2$, then $H(\mathbf X)\le ah(p)$. Indeed, the entropy of $\mathbf X$ equals the entropy of its entries on an information set, which is at most the sum of the entropies of these entries.

\subsection{Boolean tensor networks}\label{sec:network-prelim}

A Boolean tensor network consists of a graph, possibly with parallel edges, with one bit on each edge. Let $V$ and $E$ denote its vertex and edge sets. Each vertex $v$ has a function $T_v:\{0,1\}^{E(v)}\to\{0,1\}$, where $E(v)$ is the set of edges incident to $v$ (its ports). The contraction of the network is
\[
\sum_{\bx\in\{0,1\}^{E}}\prod_{v\in V} T_v(\bx|_{E(v)}),
\]
where $\bx|_{E(v)}$ denotes the bits assigned to the ports of $v$. Thus the contraction counts the assignments of bits to the edges for which every vertex function takes value $1$.

We use the following special case of OpenAI's Boolean tensor contraction theorem.

\begin{thm}[{\cite[Theorem D.1]{openaiETH}}]\label{thm:contraction}
Let $n\ge 2$ and $P\ge 1$ be integers with $P=O(n)$. Consider a bipartite Boolean tensor network with $O(n)$ edges, at most $\ceil{n^{9/10}}$ ports at each vertex, and polynomially many vertices in $n$. Assume that its description has length polynomial in $n$ and its vertex functions can be evaluated deterministically in polynomial time given the description and the bits on their ports. Then its contraction modulo $2^P$ can be computed deterministically in $2^{O(n/\sqrt{\log n})}$ bit operations and polynomial space.
\end{thm}

This follows by setting the truncation parameter in the original theorem to one and taking the tensor entries to be $0$ or $1$ in $\Z/2^P\Z$. All constants in the complexity bounds depend only on the fixed bounds in the hypotheses. In particular, it is enough to describe each vertex function by an algorithm: we do not need a table of its values.

We use such networks to count the inputs to a deterministic computation that satisfy given conditions on its outputs. Represent each operation by a vertex whose function takes value $1$ if its output bits are correct for its input bits, and $0$ otherwise. Represent a free input bit or an unused output bit by a vertex with one port that accepts both $0$ and $1$. Represent a fixed input bit by a vertex with one port that accepts only its prescribed value. Whenever a bit is needed at several operations, use a tree of vertices whose functions require all their incident bits to be equal. The tree uses a constant number of edges per copy, and every vertex of the tree has degree at most three.

To test an output condition, add vertices with functions that accept exactly the desired values. For each assignment to the free input bits, every intermediate and output bit is uniquely determined by the computation. Thus an input satisfying the tests gives exactly one assignment of edge bits accepted by every vertex function; an input failing a test gives none. The contraction equals the number of inputs satisfying the tests. If the graph is not bipartite, subdivide every edge by inserting a vertex of degree two whose function requires its two bits to agree. The resulting graph is bipartite, has twice as many edges, and has the same contraction. If the number of free bits is smaller than $P$, the count is less than $2^P$. Hence computing the contraction modulo $2^P$ as in Theorem~\ref{thm:contraction} gives the exact count.

We also need to test whether a binary vector of length $n$ is nonzero and whether its Hamming weight is at most a given integer $D$. The first test uses a binary tree of OR operations, with $O(n)$ edges and constant maximum degree. For the second test, add the bits as integers using a binary tree. At level $i\ge 1$, there are at most $\ceil{n/2^i}$ additions, and the operands and result have at most $i+1$ bits each. Summing over $1\le i\le\ceil{\log n}$ gives $O(n)$ edges. The last sum has at most $\ceil{\log(n+1)}$ bits and is compared to $D$ using one additional vertex. The weight test therefore has $O(n)$ edges and maximum degree $O(\log n)$.

\subsection{Polynomial multiplication with a linear number of edges}\label{sec:polymult}

We use the following lemma to build a Boolean tensor network for the encoding of the random code family.

\begin{lemma}\label{lem:polymult}
For every positive integer $u$, there is a deterministic computation network that takes two polynomials of degree less than $u$ over $\F_2$ as input and outputs their product. It has $O(u)$ binary edges and maximum degree $O(u^{3/4})$. Its description can be constructed in polynomial time, and each vertex function can be evaluated in polynomial time.
\end{lemma}

\begin{proof}
Write the input polynomials using the variable $X$. Let $b$ be the smallest power of $3$ with $b\ge\sqrt u$, so $b^2=O(u)$. We first show that $Y^{2b}+Y^b+1$ is irreducible over $\F_2$. Write $b=3^i$. The multiplicative order of $2$ modulo $3^{i+1}$ is $2\cdot 3^i$. Indeed, the largest power of $3$ dividing $4^{3^i}-1$ is $3^{i+1}$. For $i=0$ this holds since $4-1=3$. For the induction step, use $x^3-1=(x-1)(x^2+x+1)$ and note that $x^2+x+1$ is divisible by $3$ but not by $9$ when $x\equiv 1\pmod 3$. The order of $2$ is even since $2\equiv-1\pmod 3$, and divides $2\cdot3^i$ by Euler's theorem. The calculation of powers of $3$ rules out every smaller even divisor.

Since $Y^{3b}-1=(Y^b-1)(Y^{2b}+Y^b+1)$ has distinct roots, each root of $Y^{2b}+Y^b+1$ has multiplicative order $3b$. Its degree over $\F_2$ is the smallest positive integer $d$ for which $3b$ divides $2^d-1$, which is $2b$ by the above calculation. Thus $Y^{2b}+Y^b+1$ is irreducible.

Set $K=\F_2[Y]/(Y^{2b}+Y^b+1)$ and let $\omega$ be the residue class of $Y$ in $K$. It has order $3b$. Divide the coefficients of each input polynomial into blocks of $b$ bits, starting from the constant term. Since $u\le b^2$, each polynomial has at most $b$ blocks. View each block as a polynomial of degree less than $b$ in $Y$, and hence as an element of $K$.

To multiply the two input polynomials, compute the convolution of their two sequences of blocks over $K$. Append zeros to both sequences to obtain length $3b$, apply the discrete Fourier transform with root $\omega$, multiply corresponding entries, and apply the inverse transform. The convolution has length at most $2b-1$, so the length $3b$ transform computes it without identifying any distinct coefficients. Each coefficient of the convolution is a sum of products of two block polynomials in $Y$. It has degree at most $2b-2$ and is unchanged by reduction modulo $Y^{2b}+Y^b+1$. Thus we recover these coefficients as binary polynomials. For each convolution coefficient at position $j$, substitute $X$ for $Y$ and multiply by $X^{jb}$. Adding these polynomials gives the desired product.

It remains to bound the number of edges and the maximum degree of the network for this computation. Every element of $K$ is represented by $2b$ bits. Write $3b=b_1b_2$, where $b_1$ and $b_2$ are powers of $3$ of size $O(\sqrt b)$. The Cooley and Tukey factorization of the discrete Fourier transform \cite{cooley-tukey1965} gives two stages of transforms of lengths $b_2$ and $b_1$. To see this over $K$, write an input index as $j_1+b_1j_2$ and an output index as $k_2+b_2k_1$, where $0\le j_1,k_1<b_1$ and $0\le j_2,k_2<b_2$. Then
\[
\omega^{(j_1+b_1j_2)(k_2+b_2k_1)}
 = (\omega^{b_1})^{j_2k_2}\omega^{j_1k_2}(\omega^{b_2})^{j_1k_1}.
\]
First sum over $j_2$ using $\omega^{b_1}$ as the root for each transform of length $b_2$. Multiply by $\omega^{j_1k_2}$, then sum over $j_1$ using $\omega^{b_2}$ as the root for each transform of length $b_1$. The inverse transform has the same two stages with root $\omega^{-1}$, since the length $3b$ is odd and equals $1$ in $K$.

Represent each transform of length $b_1$ or $b_2$ by one vertex. Counting the input and output bits, its degree is $O(b^{3/2})$. Each stage has $3b$ field elements as inputs and $3b$ as outputs, so it uses $O(b^2)$ binary edges. Represent the pointwise field multiplications by one vertex each; they also use $O(b^2)$ edges in total and have maximum degree $O(b)$. Finally, shifting the block polynomials only changes their positions, and adding the overlapping coefficients takes $O(b^2)$ binary edges. The input, padding and output wires also require $O(b^2)$ edges. Each vertex checks an explicit field operation or a Fourier transform of length $O(\sqrt b)$, which can be evaluated in polynomial time. The network is therefore constructible in polynomial time. In total, it has $O(b^2)=O(u)$ edges and maximum degree $O(b^{3/2})=O(u^{3/4})$.
\end{proof}

\section{A Random Code Family Improving the GV Bound}\label{sec:linear-factor}
We now construct the random code family described in Section~\ref{sec:technical-overview}. We use the Chinese remainder decomposition of quasi-cyclic codes \cite{ling-sole2001}, allowing blocks of different lengths so that the construction works for every sufficiently large $n$.

\subsection{The random code family}\label{sec:random-family}

Fix $\varepsilon,n,D,k$ as in Theorem~\ref{thm:main}. Write $\delta=D/n$ and $R=k/n$. Thus $\varepsilon\le\delta\le 1/2-\varepsilon$ and $\varepsilon\le R\le 1-\varepsilon$. Let $B$ and $N_0$ be positive integer constants to be chosen later. For sufficiently large $n$, let $s=3^t$ be the largest power of $3$ with $N_0s\le n$. In particular, $t\ge 1$. Write
\[
n=Ns+\sum_{i=0}^{t-1}b_i3^i,
\qquad N=\floor{n/s}\in[N_0,3N_0),\qquad b_i\in\{0,1,2\}.
\]
Set $b_t=N$. Divide the $n$ coordinates into $b_i$ blocks of length $3^i$ for $i=0,\ldots,t$. We call the $N$ blocks of length $s$ the main blocks. Let $\sigma$ be the permutation that cyclically shifts each block by one coordinate. Its order is $s$.

Identify each binary block of length $3^i$ with a polynomial modulo $X^{3^i}-1$. Then $\sigma$ acts on that block by multiplication by $X$. We have
\[
\begin{gathered}
X^{3^i}-1=\prod_{j=0}^i f_j(X),\quad
f_0(X)=X-1,\quad f_j(X)=X^{2\cdot3^{j-1}}+X^{3^{j-1}}+1\ (j\ge 1).
\end{gathered}
\]
All these factors are irreducible over $\F_2$ by the order calculation in the proof of Lemma~\ref{lem:polymult}. For $0\le j\le t$, set $d_j=\deg f_j$ and $K_j=\F_2[X]/(f_j)$. Thus $d_0=1$ and $d_j=2\cdot3^{j-1}$ for $j\ge 1$. By the Chinese remainder theorem, a block of length $3^i$ is represented by $i+1$ field coordinates, where coordinate $j$ is its polynomial remainder modulo $f_j$, viewed as an element of $K_j$. For each $j$, we group coordinate $j$ from all blocks of length at least $3^j$. This gives an isomorphism of binary linear spaces
\begin{equation}\label{eq:layer-decomposition}
\F_2^n\cong\bigoplus_{j=0}^t K_j^{L_j},
\qquad L_j=\sum_{i=j}^t b_i,\qquad \sum_{j=0}^t d_jL_j=n.
\end{equation}
As in Section~\ref{sec:technical-overview}, layer $j$ consists of these $L_j$ coordinates over $K_j$. The permutation $\sigma$ multiplies each coordinate in layer $j$ by the residue class of $X$, which has order $3^j$. Hence every nonzero vector in this layer has period $3^j$. The orbit size of a nonzero binary vector is $3^j$, where $j$ is the largest index of a nonzero layer. Throughout the proof, Hamming weights refer to the original $n$ binary coordinates, not the coordinates over the fields $K_j$.

Let $k_j$ be the dimension over $K_j$ of the code in layer $j$. The total binary dimension must satisfy $\sum_{j=0}^t d_jk_j=k$. To reduce the expected number of bad orbits of size smaller than $s$, we choose smaller code dimensions for $j<t$ and increase the code dimension in layer $t$. Set $a_0=\floor{NR}-B$ and let $k_j=a_0+e_j$ for $j<t$, where $e_0\in\{0,1\}$ and $e_j\in\{0,1,2\}$ for $1\le j<t$. Divide $k-a_0s/3$ by $d_t=2s/3$ and take the integer quotient as $k_t$. Choose $e_0$ to be the parity of the remainder. After subtracting $e_0$ and dividing by $2$, write the resulting integer in base $3$ to obtain the digits $e_1,\ldots,e_{t-1}$. The original remainder is then $\sum_{j=0}^{t-1}d_je_j$. Since $\sum_{j=0}^{t-1}d_j=s/3$, we obtain
\begin{equation}\label{eq:layer-dimensions}
\begin{gathered}
\sum_{j=0}^t d_jk_j=k,\quad NR-B-1\le k_j\le NR-B+2\ (j<t),\quad k_t=NR+B/2+O(1).
\end{gathered}
\end{equation}
For the last estimate, substitute $k=Rn$ and $a_0=NR-B+O(1)$ into $k_t=\floor{3k/(2s)-a_0/2}$ and use $0\le n-Ns<s$. Since $\varepsilon\le R\le 1-\varepsilon$ and $L_j\ge N\ge N_0$, these estimates give $0<k_j<L_j$ for every $j$ when $N_0$ is sufficiently large in terms of $B$ and $\varepsilon$.

For each $j$, choose an $(L_j-k_j)\times k_j$ matrix $M_j$ uniformly at random over $K_j$, independently of the other matrices. In layer $j$, the first $k_j$ coordinates are the message and the remaining $L_j-k_j$ coordinates are its image under $M_j$. Thus the code in layer $j$ is the systematic linear code
\[
\cC_j=\{(\mathbf{x}_j,M_j\mathbf{x}_j):\mathbf{x}_j\in K_j^{k_j}\}.
\]
Let $\cC$ be the binary linear code corresponding to $\bigoplus_{j=0}^t\cC_j$ in \eqref{eq:layer-decomposition}. By \eqref{eq:layer-dimensions}, $\cC$ has dimension $k$. Each $\cC_j$ is $K_j$-linear, so $\cC$ is invariant under $\sigma$.

\begin{prop}\label{prop:orbit-expectation}
There exist positive integer constants $B,N_0$ and a constant $c>0$, depending only on $\varepsilon$, such that for all sufficiently large $n$, if $V(n,D)\le cn2^{n-k}$, then the expected number of bad orbits in $\cC$ is less than $1/2$.
\end{prop}

To prove the proposition, let $Z$ denote the number of bad orbits. For each nonempty set $J\subseteq\{0,\ldots,t\}$, let $U_J$ be the subspace of $\F_2^n$ whose coordinates in every layer outside $J$ are zero. Set $r_J=\sum_{j\in J}d_j(L_j-k_j)$, the total number of binary bits in the parts determined by the random matrices in layers indexed by $J$. Consider a vector $\bv$ whose set of nonzero layers is exactly $J$. If the first $k_j$ coordinates of any nonzero layer $j$ are all zero, then $\bv\notin\cC$, since the image of the zero message is zero. Otherwise, for each $j\in J$, the first $k_j$ coordinates form a nonzero vector $\mathbf{x}_j$. The vector $M_j\mathbf{x}_j$ is uniform in $K_j^{L_j-k_j}$: the dot product of each uniform row with the fixed nonzero vector $\mathbf{x}_j$ is uniform over $K_j$, and the rows are independent. By independence of the matrices, $\Pr(\bv\in\cC)=2^{-r_J}$. Thus every such vector belongs to $\cC$ with probability at most $2^{-r_J}$, and its orbit has size $3^{\max J}$. All vectors in such an orbit have the same set of nonzero layers. Dividing the expected number of codewords of weight at most $D$ by the orbit size for each $J$, we obtain
\begin{equation}\label{eq:orbit-expectation}
\E Z\le
\sum_{\emptyset\ne J\subseteq\{0,\ldots,t\}}
\frac{2^{-r_J}}{3^{\max J}}
\abs{\{\mathbf{v}\in U_J:\wt(\mathbf{v})\le D\}}.
\end{equation}
For an upper bound, we have counted all vectors in $U_J$ of weight at most $D$, including vectors that are zero in some layers indexed by $J$. We bound the two sums over $J$ with $t\notin J$ (orbit size smaller than $s$) and $t\in J$ (orbit size $s$) separately.

\subsection{Orbits of size smaller than \texorpdfstring{$s$}{s}}

Suppose $t\notin J$, which corresponds to orbits of size smaller than $s$. Let $d=\sum_{j\in J}d_j$, the binary dimension of the allowed vectors in each main block. For $N_0\ge 2/\varepsilon$, we have $D/(Ns)=\delta n/(Ns)\le 1/2-\varepsilon/2$, since $\delta\le 1/2-\varepsilon$ and $n/(Ns)<1+1/N$. In each main block, the allowed vectors form the same cyclic binary linear space of dimension $d$. Choose uniformly a tuple of $N$ allowed main blocks of total weight at most $D$. By invariance under cyclic shifts and permutations of the blocks, every coordinate equals $1$ with the same probability, which is at most $D/(Ns)$. Each block is determined by an information set of size $d$. Hence the entropy bound in Section~\ref{sec:prelims} shows that there are at most $2^{Nd h(D/(Ns))}$ such tuples.

The remaining blocks of $U_J$ have total dimension $\sum_{j\in J}d_j(L_j-N)$. We ignore their weight restriction and the denominator $3^{\max J}$ in \eqref{eq:orbit-expectation}. By \eqref{eq:layer-dimensions}, the contribution of $J$ is at most
\[
2^{Nd h(D/(Ns))+\sum_{j\in J}d_j(L_j-N)-r_J}
\le 2^{d\{N(h(D/(Ns))-1+R)-B+2\}}.
\]
We may assume $c\le1$. By \eqref{eq:volume} and $V(n,D)\le cn2^{n-k}$, we have $h(\delta)-1+R\le O_\varepsilon(\log n/n)$. Moreover, $D/(Ns)=\delta+O(1/N)$, so $h(D/(Ns))\le h(\delta)+O_\varepsilon(1/N)$ for sufficiently large $N_0$. Since $N<3N_0$ is bounded by a constant, for sufficiently large $n$ the exponent above is at most $d(-B+O_\varepsilon(1))$. The constant here is independent of $N_0$: for any fixed $N_0\ge 2/\varepsilon$, the term $O_\varepsilon(N\log n/n)$ is at most $1$ for all sufficiently large $n$.

Different sets $J$ give different values of $d$ because $d_j>\sum_{i=0}^{j-1}d_i$ for $j\ge 1$. Thus choosing $B$ sufficiently large, depending only on $\varepsilon$, makes the total contribution from $t\notin J$ at most $\sum_{d=1}^{\infty}2^{d(-B+O_\varepsilon(1))}<1/4$.

\subsection{Orbits of size \texorpdfstring{$s$}{s}}

Suppose $t\in J$, which corresponds to orbits of size $s$. Let $\ell=\sum_{j\notin J}d_j\le s/3$ and $b=n-Ns$. Requiring every layer outside $J$ to be zero removes $\ell$ binary dimensions from each main block. Thus the allowed vectors in each main block form a cyclic binary linear space $U$ of dimension $s-\ell$. The space $U_J$ is the product $U^N\times W$, where $W\subseteq\F_2^b$ is the space of allowed vectors in the remaining blocks.

Set $m=s/3$. For a vector $(\ba,\bb,\bc)\in U$ with three parts of length $m$, let $\by=\ba+\bb+\bc$. This coordinatewise sum is the remainder of the block polynomial modulo $X^m-1$. By the Chinese remainder theorem, it determines exactly the field coordinates with indices $0,\ldots,t-1$. Requiring the coordinates with indices outside $J$ to be zero therefore restricts $\by$ to a cyclic binary linear space of dimension $m-\ell$. Since $t\in J$, there is no restriction on coordinate $t$ in $U$, so every vector with such a sum belongs to $U$. In particular, each possible $\by$ has $2^{2m}$ preimages in $U$: choose $\ba,\bb$ arbitrarily and set $\bc=\by+\ba+\bb$.

\begin{lemma}\label{lem:three-bit-entropy}
Let $\mathbf{X}$ be a random vector in $U$ whose distribution is invariant under cyclic shifts. Suppose each coordinate of $\mathbf{X}$ equals $1$ with probability $p\in(0,1/2)$. Then
\[
H(\mathbf{X})\le (s-\ell)h(p)-\frac{2\ell}{\ln 2}p^2(1-2p)^2.
\]
\end{lemma}

\begin{proof}
Write $\mathbf{X}=(\mathbf{A},\mathbf{B},\mathbf{C})$ and $\mathbf{Y}=\mathbf{A}+\mathbf{B}+\mathbf{C}$. By invariance under cyclic shifts, all triples $(A_i,B_i,C_i)$ have the same distribution. Let $\mathbf{T}=(A,B,C)$ be the first triple and $Y=A+B+C$ over $\F_2$. The vector $\mathbf{Y}$ is determined by an information set of size $m-\ell$, so $H(\mathbf{Y})\le(m-\ell)H(Y)$. Also, by the chain rule and because conditioning cannot increase entropy,
$H(\mathbf{X}\mid\mathbf{Y})\le \sum_{i=1}^m H(A_i,B_i,C_i\mid Y_i)=mH(\mathbf{T}\mid Y)$.
Therefore
\begin{align*}
H(\mathbf{X})&=H(\mathbf{Y})+H(\mathbf{X}\mid\mathbf{Y})\le (m-\ell)H(Y)+mH(\mathbf{T}\mid Y)\\
&=(m-\ell)H(\mathbf{T})+\ell H(\mathbf{T}\mid Y).
\end{align*}
We have $H(\mathbf{T})\le3h(p)$ by subadditivity of entropy. To bound $H(\mathbf{T}\mid Y)$, let $P$ be the distribution of $(A,B,Y)$ and let $Q=\operatorname{Bern}(p)^{\otimes2}\otimes P_Y$, where $P_Y$ denotes the distribution of $Y$. Under $Q$, the first two bits are independent Bernoulli bits and are independent of the last bit. Since $C=A+B+Y$, we have
\[
2h(p)-H(\mathbf{T}\mid Y)=2h(p)-H(A,B\mid Y)=D_2(P\Vert Q).
\]
Under $P$, the event $A+B+Y=1$ over $\F_2$ has probability $p$. Under $Q$, it has probability $2p(1-p)+P_Y(1)(1-2p)^2\ge2p(1-p)$. By Pinsker's inequality, $D_2(P\Vert Q)\ge (2/\ln 2)p^2(1-2p)^2$. Substituting this lower bound on $D_2(P\Vert Q)$ and $H(\mathbf{T})\le3h(p)$ into the entropy inequality gives the result.
\end{proof}

We next bound the number of vectors of weight at most $D$ in $U_J$. We need to bound this count with the same factor $n^{-1/2}$ as in \eqref{eq:volume}. For $0<z\le1$, define
\[
A(z)=\sum_{\mathbf{x}\in U_J}z^{\wt(\mathbf{x})},
\qquad P_z(\mathbf{x})=\frac{z^{\wt(\mathbf{x})}}{A(z)}\quad(\mathbf{x}\in U_J).
\]
Choose $z$ so that the expected weight under $P_z$ equals $D$. Such a $z$ exists because the expected weight is continuous in $z$, tends to zero as $z$ tends to zero, and is at least $Ns/2>D$ at $z=1$. Indeed, when $z=1$, the distribution on each main block is uniform on $U$. Since $U$ is a nonzero cyclic binary linear space, every coordinate in a main block is uniform in $\F_2$. The inequality $Ns/2>D$ follows from $D/(Ns)\le 1/2-\varepsilon/2$ for $N_0\ge 2/\varepsilon$.

Under $P_z$, the $N$ main blocks and the vector of the remaining $b$ coordinates are mutually independent, since their weights add and $U_J=U^N\times W$. The distribution of each main block is invariant under cyclic shifts. Let $p$ be the probability that a coordinate in a main block equals $1$. Since $0\le D-Nsp\le b<s$, we have $|p-\delta|\le1/N$. For $N_0\ge 2/\varepsilon$, it follows that $\varepsilon/2\le p\le 1/2-\varepsilon/2$.

Let $\mathbf{X}$ be drawn from $P_z$.

\begin{lemma}\label{lem:weight-point-probability}
We have $\max_{w\in\Z}\Pr(\wt(\mathbf{X})=w)\le O_\varepsilon(n^{-1/2})$.
\end{lemma}

\begin{proof}
First we show that $z$ is bounded away from zero and one. Since $A(z)\ge1$ and $H(\mathbf{X})=\log A(z)-D\log z\le n$, we have $z\ge2^{-1/\delta}\ge 2^{-1/\varepsilon}$.

Condition on the vector $\mathbf{Y}=\mathbf{A}+\mathbf{B}+\mathbf{C}$ in each main block. Given these vectors, every collection of triples with the prescribed parities is allowed. Its probability is proportional to $z$ raised to its total weight. Thus all the triples in the main blocks are independent under this conditioning. A triple of parity zero has weight $0$ or $2$, with probability $3z^2/(1+3z^2)$ of having weight $2$. A triple of parity one has weight $1$ or $3$, with probability $z^2/(3+z^2)$ of having weight $3$. The difference between the two mean weights (parity one minus parity zero) is $3(1-z^2)^2/((3+z^2)(1+3z^2))\ge0$. Thus the expected weight $3p$ of any triple before conditioning is at least $6z^2/(1+3z^2)$, which gives $z\le\sqrt{p/(2-3p)}\le\sqrt{(1-\varepsilon)/(1+3\varepsilon)}$. Both bounds on $z$ depend only on $\varepsilon$.

Condition also on the remaining $b$ coordinates. At least half of the $Ns/3$ triples in the main blocks have the same parity. Their total weight is a constant plus twice a binomial random variable with at least $Ns/6$ trials. Its success probability is bounded away from zero and one by the bounds on $z$. By Stirling's formula, its maximum point probability is $O_\varepsilon(n^{-1/2})$, since $Ns>n(1-1/N)$. Adding the weights of the other independent triples cannot increase the maximum probability of any one value. The bound holds for every choice of the vectors on which we have conditioned, and hence also without conditioning.
\end{proof}

There are $A(z)z^{-w}\Pr(\wt(\mathbf{X})=w)$ vectors of weight $w$ in $U_J$. Since $H(\mathbf{X})=\log A(z)-D\log z$, we obtain
\begin{align}\label{eq:ball-in-subspace}
\abs{\{\mathbf{x}\in U_J:\wt(\mathbf{x})\le D\}}=2^{H(\mathbf{X})}\sum_{w=0}^D z^{D-w}\Pr(\wt(\mathbf{X})=w)\le O_\varepsilon(n^{-1/2})\,2^{H(\mathbf{X})}.
\end{align}
The inequality follows from Lemma~\ref{lem:weight-point-probability} and $\sum_{w=0}^D z^{D-w}\le 1/(1-z)=O_\varepsilon(1)$.

It remains to bound the entropy of $\mathbf{X}$ in terms of $r_J$. This comparison accounts for the increase in the probability bound $2^{-r_J}$ when some layers are zero. We first estimate the probability that a random vector in $\F_2^b$ with independent Bernoulli coordinates lies in $W$.

\begin{lemma}\label{lem:remaining-blocks}
Let $Q=\operatorname{Bern}(\delta)^{\otimes b}$. Then $\log Q(W)\le -\sum_{j\notin J}d_j(L_j-N)+O_\varepsilon(\ell)$.
\end{lemma}

\begin{proof}
If $\ell=0$, then $W=\F_2^b$ and the result holds. Otherwise, let $u=\max\{j:j\notin J\}$ and $v=3^u$. Since $d_u\le\ell$, we have $v\le3\ell/2$. The remaining blocks shorter than $v$ contain at most $\sum_{i=0}^{u-1}2\cdot3^i=v-1$ coordinates in total. Their total codimension is at most their total length. Ignoring their restrictions therefore costs at most $O(\ell)$ in the desired bound.

Consider a remaining block of length $3^i\ge v$. Let $W_i\subseteq\F_2^{3^i}$ be its allowed space. It has codimension $\ell$ because all layers outside $J$ have index at most $u$. All defining linear equations of $W_i$ depend only on the polynomial modulo $X^v-1$, or equivalently on the sum of its $3^{i-u}$ parts of length $v$. Hence every vector in the dual space $W_i^\perp$ is obtained by repeating a vector from an $\ell$-dimensional binary linear space of length $v$, exactly $3^{i-u}$ times. Let $\beta=1-2\delta$ and $Q_i=\operatorname{Bern}(\delta)^{\otimes3^i}$. If $\mathbf{x}$ is drawn from $Q_i$, then $\E[(-1)^{\mathbf{x}\cdot\by}]=\beta^{\wt(\by)}$. By orthogonality of binary characters,
\[
Q_i(W_i)=2^{-\ell}\sum_{\by\in W_i^\perp}\beta^{\wt(\by)}
\le2^{-\ell}(1+\beta^{3^{i-u}})^\ell.
\]
For the inequality, choose an information set of size $\ell$ in the space of length $v$. Each of the $2^\ell$ binary patterns on the information set occurs once. The corresponding repeated vector has weight at least $3^{i-u}$ times the weight of the pattern.

There are at most two remaining blocks of each length. Since $0<\beta\le 1-2\varepsilon$, we have $\sum_{a=0}^{\infty}\log(1+\beta^{3^a})=O_\varepsilon(1)$, by comparison with a geometric series. The logarithm of the product of the probabilities for blocks of length at least $v$ is therefore at most the negative of their total codimension plus $O_\varepsilon(\ell)$. Including the shorter blocks costs at most $O(\ell)$ as shown above. The total codimension of $W$ is $\sum_{j\notin J}d_j(L_j-N)$, proving the lemma.
\end{proof}

Let $P_W$ be the marginal distribution of $P_z$ on $W$. Its expected weight is $D-Nsp$. By the nonnegativity of relative entropy between $P_W$ and $Q$ conditioned on $W$,
\[
H(P_W)\le b h(\delta)+(D-Nsp-b\delta)h'(\delta)+\log Q(W).
\]
Indeed, for $\mathbf{x}\in W$, we have $Q(\mathbf{x}\mid W)=\delta^{\wt(\mathbf{x})}(1-\delta)^{b-\wt(\mathbf{x})}/Q(W)$. Taking the expectation of $-\log Q(\mathbf{x}\mid W)$ under $P_W$ gives the right hand side.

Since $\varepsilon/2\le p\le 1/2-\varepsilon/2$, we have $(2/\ln 2)p^2(1-2p)^2\ge\varepsilon^4/2$. By Lemma~\ref{lem:three-bit-entropy}, the entropy of the $N$ main blocks is at most $N(s-\ell)h(p)-N\ell\varepsilon^4/2$. By concavity, $h(p)\le h(\delta)+(p-\delta)h'(\delta)$. Also, $D-Nsp-b\delta=-Ns(p-\delta)$. Thus when adding the entropy of the main blocks and that of $P_W$, the two terms containing $Ns(p-\delta)h'(\delta)$ cancel. The remaining term $-N\ell(p-\delta)h'(\delta)$ is $O_\varepsilon(\ell)$ because $|p-\delta|\le1/N$ and $h'(\delta)=O_\varepsilon(1)$. Applying Lemma~\ref{lem:remaining-blocks}, we obtain
\[
H(\mathbf{X})\le(n-N\ell)h(\delta)-N\ell\varepsilon^4/2-
\sum_{j\notin J}d_j(L_j-N)+O_\varepsilon(\ell).
\]
By \eqref{eq:layer-dimensions}, $n-k=\sum_{j=0}^t d_j(L_j-k_j)$ and $NR-k_j\le B+1$ for $j<t$. Subtracting $r_J=n-k-\sum_{j\notin J}d_j(L_j-k_j)$ from the last bound gives
\[
H(\mathbf{X})-r_J
\le (n-N\ell)(h(\delta)-1+R)-N\ell\varepsilon^4/2+(B+O_\varepsilon(1))\ell.
\]
After fixing $B$, we choose $N_0$ sufficiently large in terms of $\varepsilon$ and $B$ so that all the preceding estimates hold and $B+O_\varepsilon(1)\le N\varepsilon^4/4$. This is possible because $N\ge N_0$ and the implicit constant in $O_\varepsilon(1)$ is independent of $N_0$.

By \eqref{eq:volume} and $V(n,D)\le cn2^{n-k}$, we have $n(h(\delta)-1+R)\le \frac32\log n+\log c+O_\varepsilon(1)$. For fixed $c>0$ and sufficiently large $n$, the right hand side is positive. Since $0<n-N\ell\le n$, the same bound holds for $(n-N\ell)(h(\delta)-1+R)$. Using \eqref{eq:ball-in-subspace} and $3^{\max J}=s$, the contribution of $J$ to \eqref{eq:orbit-expectation} is therefore at most
\[
\frac{O_\varepsilon(n^{-1/2})}{s}\,2^{H(\mathbf{X})-r_J}
\le O_\varepsilon(1)c\frac{n}{s}2^{-N\ell\varepsilon^4/4}.
\]
Distinct $J$ containing $t$ give distinct values of $\ell$ because $d_j>\sum_{i=0}^{j-1}d_i$ for $j\ge 1$. Their total contribution is at most
\[
O_\varepsilon(1)c\frac{n}{s}\sum_{\ell=0}^{\infty}2^{-N\ell\varepsilon^4/4}.
\]
Since $n/s<3N_0$ and $N\ge N_0$, we can choose $c>0$ sufficiently small after fixing $B$ and $N_0$ to make this expression less than $1/4$. The contribution from $t\notin J$ is also less than $1/4$. This completes the proof of Proposition~\ref{prop:orbit-expectation}.

\section{Construction Improving the GV Bound}\label{sec:algorithm}
We now prove Theorem~\ref{thm:main} by choosing the matrices $M_0,\ldots,M_t$ of the random code family deterministically. We first describe the algorithm for fixed $B,N_0$, and then show how to choose these constants.

\subsection{Computing the conditional expectation}

Recall that each element of $K_j$ is given by $d_j$ binary bits in its polynomial basis. Thus the matrices $M_0,\ldots,M_t$ are specified by
$a=\sum_{j=0}^t d_jk_j(L_j-k_j)$ bits, which are independent and uniform in the random construction. Order these random bits by matrix, row, column, and polynomial coefficient, and call the resulting binary vector the seed. For a fixed prefix $\mathbf{w}$ of the seed, let $\abs{\mathbf{w}}$ denote its length. The remaining $a-\abs{\mathbf{w}}$ bits are still independent and uniform.

A message is a vector in $\bigoplus_{j=0}^t K_j^{k_j}$, represented by $k$ binary bits. Its part $\mathbf{x}_j$ in layer $j$ is encoded as $(\mathbf{x}_j,M_j\mathbf{x}_j)$. Thus this layer of the codeword is zero if and only if $\mathbf{x}_j$ is zero. For $0\le h\le t$, let $A_h(\mathbf{w})$ be the number of pairs of a seed extending $\mathbf{w}$ and a message whose codeword is nonzero, has weight at most $D$, and has orbit size $3^h$. The nonzero and orbit size conditions are equivalent to requiring that the message be nonzero in layer $h$ and zero in every layer with index larger than $h$. Each orbit of size $3^h$ contains $3^h$ codewords, and every codeword has a unique message. Consequently, $A_h(\mathbf{w})/3^h$ is the sum of the numbers of bad orbits of size $3^h$ over all seeds extending $\mathbf{w}$.

Recall that $Z$ counts bad orbits and $s=3^t$. Define the integer
\[
T(\mathbf{w})=\sum_{h=0}^t 3^{t-h}A_h(\mathbf{w}).
\]
There are $2^{a-\abs{\mathbf{w}}}$ equally likely seeds extending $\mathbf{w}$. Dividing each $A_h(\mathbf{w})$ by $3^h$ and averaging over these seeds gives
\[
\E[Z\mid\mathbf{w}]=\frac{T(\mathbf{w})}{s\,2^{a-\abs{\mathbf{w}}}},
\]
where the expectation is conditioned on the seed starting with $\mathbf{w}$.

For the parameters in Proposition~\ref{prop:orbit-expectation}, the initial expectation is less than $1$. Let $\mathbf{w}b$ denote the prefix obtained by appending $b\in\F_2$ to $\mathbf{w}$. Since the next random bit is uniform, the conditional expectation at $\mathbf{w}$ is the average of those at $\mathbf{w}0$ and $\mathbf{w}1$. The two new prefixes have the same length and hence the same denominator in the preceding formula. We therefore choose the next bit by comparing $T(\mathbf{w}0)$ and $T(\mathbf{w}1)$ and taking the smaller value. The conditional expectation never increases. Only two values of $T$ are needed at each of the $a$ steps, without enumerating all seeds. Once all bits are fixed, the conditional expectation equals the actual number $Z$ of bad orbits, a nonnegative integer less than $1$. Hence $Z=0$.

It remains to compute $T(\mathbf{w})$ efficiently.

\subsection{Computing the counts in subexponential time}\label{sec:compute-counts}

We now construct a Boolean tensor network whose contraction equals $A_h(\mathbf{w})$. Its free inputs are the unfixed seed bits and the $k$ message bits; the bits of the prefix $\mathbf{w}$ are fixed. The network encodes the message in each layer, recovers the binary codeword, and checks that it is nonzero, has weight at most $D$, and has orbit size $3^h$. We show that, for fixed $N_0$, it has $O(n)$ edges and maximum degree $O(n^{3/4})$, with implicit constants depending only on $N_0$.

\paragraph{Encoding in each layer.}
The matrix $M_j$ has $(L_j-k_j)$ rows and $k_j$ columns over $K_j$. For $j\ge 1$, Lemma~\ref{lem:polymult} gives a network that multiplies two polynomials of degree less than $d_j$ over $\F_2$. To multiply two elements of $K_j$, we must reduce their polynomial product modulo $f_j=X^{2\cdot 3^{j-1}}+X^{3^{j-1}}+1$. Since $f_j$ divides $X^{3^j}-1$, we can first reduce modulo $X^{3^j}-1$ by adding coefficients whose indices are congruent modulo $3^j$. From the resulting polynomial of degree less than $3^j$, replace each monomial of degree at least $2\cdot 3^{j-1}$ using $X^{2\cdot 3^{j-1}}=X^{3^{j-1}}+1$ modulo $f_j$. Both reductions use $O(d_j)$ binary additions. Thus each multiplication in $K_j$ uses $O(d_j)$ edges and has maximum degree $O(d_j^{3/4})$. For $j=0$, all operations are over $\F_2$.

For each row of $M_j$, compute and add the $k_j$ products of field elements to obtain the corresponding coordinate of $M_j\mathbf{x}_j$. Field addition in the polynomial basis is binary addition of the corresponding coefficients. Including the copies of the message bits and these additions, all the matrix products use $O(\sum_{j=0}^t d_jL_j^2)$ edges. By $L_j\le N+2(t-j)$, $d_j\le 3^j$, $s=3^t$ and $N_0\le N<3N_0$, we have
\[
\sum_{j=0}^t d_jL_j^2
\le s\sum_{u=0}^{\infty}3^{-u}(N+2u)^2
=O_{N_0}(n).
\]
In particular, the seed length $a$ is $O_{N_0}(n)$.

\paragraph{Recovering the binary coordinates.}
To recover each block of length $3^i$, we need to reconstruct its polynomial from its remainders modulo $f_0,\ldots,f_i$. For $i=0$, the remainder modulo $f_0$ is the block itself. For $i\ge 1$, set $m=3^{i-1}$ and write the desired polynomial as $A+X^mB+X^{2m}C$, where $A,B,C$ have degree less than $m$. Use the first $i$ remainders to recursively recover the remainder modulo $X^m-1$, which is $P=A+B+C$. Write the given remainder modulo $f_i=X^{2m}+X^m+1$ as $Q+X^mS$, where $Q,S$ have degree less than $m$. Reducing the desired polynomial modulo $f_i$ gives $Q=A+C$ and $S=B+C$. We can therefore recover $A,B,C$ as follows:
\[
 C=P+Q+S,\qquad A=Q+C,\qquad B=S+C.
\]
The recursion uses $O(m)$ binary additions at this step and reduces the block length by a factor of $3$. The total number of edges needed to recover a block of length $3^i$ is $O(3^i)$. Hence recovering all binary coordinates uses $O(n)$ edges.

\paragraph{Checking the conditions.}
To check that the codeword is nonzero and has orbit size $3^h$, it suffices to test that the message is nonzero in layer $h$ and zero in every layer with index larger than $h$. We also test whether the recovered binary codeword has Hamming weight at most $D$. The tests described in Section~\ref{sec:network-prelim} enforce these conditions using $O(n)$ edges.

Each pair of a seed extending $\mathbf{w}$ and a message determines all the intermediate and output bits uniquely. The resulting assignment of bits to the edges satisfies every vertex function if and only if the pair is counted by $A_h(\mathbf{w})$. Hence the contraction equals $A_h(\mathbf{w})$.

The network has $O(n)$ edges, as shown above. Its maximum degree is $O(n^{3/4})$ by Lemma~\ref{lem:polymult}: all other operations use vertices of degree at most $O(\log n)$, and copies of bits can be made with trees of constant degree. The description has polynomial length and can be constructed in polynomial time. All vertex functions can be evaluated in polynomial time. Subdividing the edges as in Section~\ref{sec:network-prelim} makes the graph bipartite, doubles the edge count, and adds only vertices of degree two. Thus the graph still has $O(n)$ edges and $O(n)$ vertices, since no isolated vertices are needed. For sufficiently large $n$, its maximum degree is at most $\ceil{n^{9/10}}$. The number of free input bits is at most $a+k=O(n)$. Set $P=a+k+1$. Since there are at most $2^{a+k}$ assignments to the free inputs, the count lies in $[0,2^P)$. Theorem~\ref{thm:contraction} computes its contraction modulo $2^P$. Since the count is smaller than $2^P$, this gives $A_h(\mathbf{w})$ exactly in $2^{O_{N_0}(n/\sqrt{\log n})}$ bit operations and polynomial space.

Each value of $T$ requires $t+1$ such counts and arithmetic on integers of $O_{N_0}(n)$ bits. We compute two values of $T$ per step for $a$ steps. Since $a=O_{N_0}(n)$ and $t=O(\log n)$, this requires only $O_{N_0}(n\log n)$ calls to the contraction algorithm, each taking subexponential time without enumerating its inputs. The algorithm reuses the workspace after each call. Encoding the standard basis vectors at the end takes polynomial time. For fixed $N_0$, the algorithm therefore takes $2^{O_{N_0}(n/\sqrt{\log n})}$ bit operations and uses polynomial space.

The algorithm does not need to know the constants $B$ and $N_0$ from Proposition~\ref{prop:orbit-expectation} in advance. It tests positive integer pairs $(B,N_0)$ in order of increasing $B+N_0$, breaking ties by increasing $B$. Skip pairs with $3N_0>n$ or for which some $k_j$ does not satisfy $0<k_j<L_j$. Use the first pair for which $T(\mathbf{w})<s2^a$ at the empty prefix $\mathbf{w}$. This ensures that the initial expectation is less than $1$. By Proposition~\ref{prop:orbit-expectation}, a fixed pair passes the test for all sufficiently large $n$ under the hypotheses of Theorem~\ref{thm:main}. Hence the number of pairs tested and both entries of every tested pair are bounded by constants depending only on $\varepsilon$. Each test computes one value of $T$ and takes $2^{O_\varepsilon(n/\sqrt{\log n})}$ bit operations and polynomial space. The same bounds hold for the bit fixing stage. This proves Theorem~\ref{thm:main}.

Algorithm~\ref{alg:construction} gives the complete deterministic construction, including the choice of the parameters, the computation of the conditional expectations, and the output of the generator matrix.

\begin{algorithm}[H]
\caption{Deterministic construction of a binary linear code}
\label{alg:construction}
\small
\textbf{Input:} Integers $n,D,k$ satisfying the hypotheses of Theorem~\ref{thm:main}.

\textbf{Output:} A generator matrix of a binary linear code of length $n$, dimension $k$, and minimum distance at least $D+1$.

\medskip
\textbf{Computing $T(\mathbf{w})$:} For each $h=0,\ldots,t$, build the network in Section~\ref{sec:compute-counts} for $A_h(\mathbf{w})$ and apply Theorem~\ref{thm:contraction} modulo $2^{a+k+1}$ to obtain $A_h(\mathbf{w})$ exactly. Return $T(\mathbf{w})=\sum_{h=0}^t 3^{t-h}A_h(\mathbf{w})$.

\begin{enumerate}[label=\arabic*.,leftmargin=*,itemsep=4pt,topsep=4pt]
\item \textbf{Choose the block lengths and code dimensions in the layers.}
Test positive integer pairs $(B,N_0)$ in increasing order of $B+N_0$, breaking ties by increasing $B$.
  \begin{enumerate}[label=(\alph*),leftmargin=*,itemsep=2pt,topsep=2pt]
  \item Skip the pair if $3N_0>n$. Otherwise, compute $s=3^t$, the block multiplicities $b_i$, the fields $K_j$, and the layer lengths $L_j$ and code dimensions $k_j$ as in Section~\ref{sec:random-family}.
  \item Skip the pair if any $k_j$ fails to satisfy $0<k_j<L_j$.
  \item Set $a=\sum_{j=0}^t d_jk_j(L_j-k_j)$, order the $a$ seed bits by matrix, row, column, and polynomial coefficient, and let $\mathbf{w}$ be the empty prefix. Compute $T(\mathbf{w})$. If $T(\mathbf{w})<s2^a$, retain this pair and proceed to Step~2.
  \end{enumerate}
\item \textbf{Fix all seed bits.}
While $\abs{\mathbf{w}}<a$, compute $T(\mathbf{w}0)$ and $T(\mathbf{w}1)$. If $T(\mathbf{w}0)\le T(\mathbf{w}1)$, append $0$ to $\mathbf{w}$; otherwise append $1$.
\item \textbf{Output the generator matrix.}
Interpret the fixed seed bits as the matrices $M_0,\ldots,M_t$. Encode the $k$ standard basis vectors of $\F_2^k$ using these matrices and the Chinese remainder reconstruction in Section~\ref{sec:compute-counts}. Output the $k$ resulting binary codewords as the rows of the generator matrix.
\end{enumerate}
\end{algorithm}

\paragraph{AI Disclosure.}
GPT 6.3 Astra provided the ideas and proofs in this paper and assisted in polishing the writing. The authors take full responsibility for the correctness of this paper.

\bibliographystyle{alpha}
\setlength{\bibsep}{4pt}
\bibliography{refs}

\end{document}